\documentclass[conference]{IEEEtran}
\IEEEoverridecommandlockouts
\usepackage{cite}
\usepackage{amsmath,amssymb,amsfonts}
\usepackage{algorithm}
\usepackage{algpseudocode}
\usepackage{graphicx}
\usepackage{textcomp}
\usepackage{xcolor}
\usepackage{url}
\usepackage{multirow}
\usepackage{enumitem} 
\usepackage[subrefformat=parens,labelformat=parens]{subfig}
\algrenewcommand\algorithmicrequire{\textbf{Input:}}
\algrenewcommand\algorithmicensure{\textbf{Output:}}

\usepackage{wrapfig}

\renewcommand{\baselinestretch}{0.915} 

\def\BibTeX{{\rm B\kern-.05em{\sc i\kern-.025em b}\kern-.08em
    T\kern-.1667em\lower.7ex\hbox{E}\kern-.125emX}}
\IEEEaftertitletext{\vspace{-2.0\baselineskip}} %
\begin{document}

\title{STELLAR-3D: A Structured Thermal- and Warpage-aware LLM-aided Floorplanning Framework for 3D ICs}
\vspace{-40pt}
\author{
    \IEEEauthorblockN{Haotian Lu, Jincong Lu, Shanmukh Racha and Sheldon X.-D. Tan}
    \IEEEauthorblockA{Department of Electrical and Computer Engineering, University of California, Riverside, CA 92521}
    \IEEEauthorblockA{\textit{Email}: hlu123@ucr.edu, stan@ece.ucr.edu}
}
\maketitle

\begin{abstract}
\label{abstract}
As technology nodes continue to scale, 3D ICs offer compelling advantages over conventional 2D ICs in power efficiency and performance. 
However, 3D integration introduces strong cross-tier coupling and complex multi-physics interactions, making reliability-aware floorplanning substantially more challenging than its 2D counterpart. 
In particular, reliability metrics such as hotspot temperature and thermal warpage often compete with conventional floorplanning objectives, necessitating careful trade-offs under expensive multi-physics evaluations. 
In this paper, we present \textit{STELLAR-3D}, an LLM-aided closed-loop optimization framework for reliability-aware 3D IC floorplanning that considers coupled multi-physics effects, including hotspot temperature and thermal warpage. 
\textit{STELLAR-3D} employs an LLM agent to intelligently generate candidate floorplan modifications and leverages efficient and accurate evaluators to provide quantitative feedback on both reliability and design objectives such as HPWL and legality, enabling iterative refinement toward improved reliability while maintaining competitive design quality.
Numerical experiments on multiple benchmarks show that \textit{STELLAR-3D} improves reliability metrics on small-to-moderate-scale circuits, reducing hotspot temperature and thermal warpage by 3.8\% and 3.6\%, respectively, while incurring an average HPWL overhead of 9\%.  
\end{abstract}


\section{Introduction}
\label{sec:Introduction}

As technology scaling approaches fundamental physics and economic limits, traditional two-dimensional (2D) integrated circuit (IC) design faces increasing challenges in sustaining performance improvement, reliability, and yield. 2.5D/3D design paradigms have emerged as a promising solution by enabling vertical integration of multiple dies, significantly shortening interconnect lengths and improving bandwidth density through multi-tier stacking. 
However, 3D stack also introduces tightly coupled reliability challenges that are difficult to address during physical design~\cite{Naffziger_ISSCC20, Herrault_MWCL20}.

In 3D floorplanning, designers must jointly determine tier assignment and in-tier placement of heterogeneous modules or chiplets to optimize traditional objectives such as wirelength and overlap while accounting for multi-physics reliability effects. 
Reliability factors are further intertwined with placement decisions~\cite{cong2006thermal, Emma_3DStacking}.
Compact layouts that reduce wirelength may increase local power density and stress concentration, while spreading modules to mitigate thermal or stress risks can degrade interconnect metrics. 
Consequently, thermal- and warpage-aware reliability-constrained 3D floorplanning becomes a large-scale optimization problem with competing objectives that demands scalable optimization strategies.

Early research on 3D floorplanning mainly falls into heuristic search and learning-based paradigms. Simulated annealing (SA) and related heuristic algorithms~\cite{B_tree_ASPDAC10, B_tree_DAC00} remain popular due to their simplicity and interpretability, but their effectiveness depends heavily on carefully designed local perturbations, handcrafted cost weights, and extensive trial-and-error tuning. These limitations become more pronounced in 3D settings with heterogeneous modules and additional thermal and warpage considerations. More recently, deep reinforcement learning (RL) has been explored to learn placement policies that operate directly on grid-based representations~\cite{GraphPlace, DeepPlace, MaskPlace}, for example via actor–critic methods in hybrid action spaces~\cite{NEURIPS2024_FlexPlanner}. While RL significantly reduces decision making cost once trained, it typically incurs non-trivial training overhead and requires delicate reward shaping to balance multiple coupled objectives and constraints. Moreover, policy performance may degrade under distribution shifts such as new circuit topologies or modified constraint limits, often necessitating re-training or fine-tuning with non-negligible overhead. These challenges motivate a decision-making framework that can incorporate multi-physics feedback and adapt to changing objectives with minimal re-engineering.

Recent advances in large language models (LLMs) have enabled a new class of agentic decision-making workflows that combine natural-language reasoning with tool use and external feedback from prompts, and have shown promising performance in EDA~\cite{ADO_LLM, ChatDSE, LEDRO, LATENT}. Rather than optimizing objectives solely through gradient-based training or handcrafted heuristics, an LLM agent can iteratively propose candidate actions, query a domain-specific evaluator for quantitative feedback, and refine decisions based on constraint violations and objective improvements. This paradigm is particularly appealing for reliability-constrained 3D floorplanning, where multiple metrics and conflicting constraints, including HPWL, overlap, hotspot temperature, and maximum thermo-mechanical stress, can be computed by fast analytical or surrogate evaluators. 
By encoding design objectives explicitly and leveraging evaluator-guided feedback at inference time, an LLM-based agent has the potential to adapt to new circuits and modified thermal or stress limits with minimal re-engineering while still producing reliability-aware floorplan designs.

In this work, we propose \textit{STELLAR-3D}, an LLM-aided floorplan optimization framework in which the LLM acts as an adaptive decision-making agent for reliability-aware 3D IC floorplanning.
By explicitly incorporating thermal hotspot and thermal warpage considerations into the optimization loop, the framework supports multi-physics-aware design exploration while maintaining competitive wirelength performance.
The major contributions of this work are summarized as follows:
\begin{itemize}[leftmargin=1em, labelsep=0.5em, parsep=2.5pt]
\item We propose a novel LLM-aided 3D IC floorplan optimization framework that integrates fast numerical thermal and warpage evaluators into the decision loop. The framework enables iterative floorplan refinement guided by feedback on design metrics including multi-physics reliability for 3D IC floorplan design.

\item We develop an LLM-driven decision-making strategy based on a carefully designed system prompt and iterative feedback prompts. By incorporating information from previous trials and evaluator feedback, the LLM can adaptively propose and refine floorplan actions during the optimization.

\item Experimental results on multiple 3D IC benchmarks show that \textit{STELLAR-3D} improves reliability-oriented metrics on small-to-moderate-scale circuits, reducing hotspot temperature and thermal warpage by 3.8\% and 3.6\%, respectively, while maintaining competitive wirelength performance with an average HPWL overhead of 9\%.
\end{itemize}

\section{Related Works}




\subsection{Existing 3D IC Floorplan Methods}

Early studies on floorplanning mainly relied on representation based optimization and analytical modeling. Classical representation schemes, such as sequence-pair~\cite{Murata_TCAD96}, corner-block-list~\cite{Hong_ICCAD00}, and B$^*$-tree~\cite{B_tree_DAC00}, provided compact encodings of floorplan topology and formed the basis of many early 2D and 3D floorplanning approaches. In parallel, analytical methods modeled floorplanning objectives directly in continuous space and optimized block coordinates through gradient-based procedures~\cite{Li_TCAD22_PeF, Huang_ICCAD23_Floorplan}. These early methods established the algorithmic foundation of floorplanning, but they were primarily developed for wirelength- and area-driven optimization and were less suited to the coupled reliability constraints that arise in modern multi-tier 3D IC design.

Heuristic-based methods remain a dominant paradigm for floorplanning in both 2D and 3D IC design. 
Classical approaches typically encode a floorplan by a handcrafted topological representation, and optimize the encoded solution through simulated annealing or other rule-based search strategies. 
Several of these techniques have also been extended to 3D IC floorplanning, where tier assignment and inter-tier placement must be jointly optimized~\cite{B_tree_ASPDAC10}. 
More recently, search-based methods beyond classical representations, such as wire-mask-guided black-box optimization for macro placement, have also been explored~\cite{WireMask_NeurIPS23}. 
Although these methods provide strong search flexibility, their performance still depends heavily on handcrafted search operators and objective design, which makes them harder to adapt under coupled thermal and thermo-mechanical reliability constraints.

Learning-based methods, especially reinforcement learning (RL)-based approaches, have recently been explored for floorplanning and placement optimization. GraphPlace~\cite{GraphPlace}, DeepPlace~\cite{DeepPlace}, and MaskPlace~\cite{MaskPlace} learn placement policies directly from graph or visual representations and reduce the dependence on handcrafted search rules. 
FlexPlanner~\cite{NEURIPS2024_FlexPlanner} further extends RL-based floorplanning to 3D IC with hybrid action space and multi-modality representation. 
Learning-based approaches have also been extended to thermal-aware 3D IC floorplanning, where end-to-end learning frameworks have been proposed to jointly handle fixed-outline placement under thermal objectives~\cite{TVLSI23_LearningThermal3D}.
However, such methods typically require substantial training data and often generalize poorly across different circuit configurations without retraining.

\subsection{LLM-aided Design Automation}
With recent advances in LLMs, studies have begun to explore the use of LLMs in EDA across a broad range of tasks including autonomous tool interaction, design-space exploration (DSE), and feedback-driven optimization. 
ChatEDA~\cite{ChatEDA} demonstrates that LLMs can serve as autonomous agents for EDA by interacting with external tools and flow environments, thereby extending the role of LLMs beyond prompt-based assistance to tool-augmented design automation. 
In the context of optimization, ChatDSE~\cite{ChatDSE} applies LLMs to microarchitecture DSE, showing that inference-time reasoning can be used to guide design decisions without task-specific retraining. 
More recently, LEDRO~\cite{LEDRO} and LATENT~\cite{LATENT} further move towards iterative closed-loop optimization. LEDRO employs an LLM to progressively refine the search region for analog circuit sizing by leveraging optimizer and simulator feedback, while LATENT uses an LLM agent and follows ReACT format~\cite{ReACT} to iteratively modify analog netlists under feedback from syntax checking, simulation, and diagnosis tools. 
These studies demonstrate the growing potential of LLM-guided optimization loops in EDA. However, existing efforts mainly focus on general design automation, analog sizing, or security-oriented netlist modification, and direct application to reliability-aware 3D IC floorplanning with coupled thermal and warpage feedback remains limited.
The proposed \textit{STELLAR-3D} framework is therefore developed to bridge this gap.
\section{Proposed STELLAR-3D Framework for Reliability-aware 3D IC Floorplan}
\label{sec:model}

\subsection{Problem Formulation}

We formulate the problem as a multi-objective optimization (MOO) problem.
Let $\mathbf{P}$ denote a $\mathcal{V}$-module candidate floorplan, where each module $M_i,\ i\in\mathcal{V}$ with size $(w_i, h_i)$ and power density $p_i$ is characterized by its central location $(x_i,y_i)$ and tier assignment $z_i$, while each terminal in $\mathbf{P}$ has a fixed location $(x_t, y_t)$.
The optimization jointly considers electrical quality, physical legality, and reliability-related metrics.
The resulting formulation is given in Eq.~\eqref{eq:MOO},
\begin{equation}
\small
\begin{aligned}
\min_{\mathbf{P}} \quad 
\Big[
& f_1(\mathbf{P})=\mathrm{HPWL}(\mathbf{P}),\;
f_2(\mathbf{P})=\mathrm{Overlap}(\mathbf{P}) +\mathrm{OOB}(\mathbf{P}),\;\\
&f_3(\mathbf{P})=\max \mathcal{T}(\mathbf{P};\{p_i\}),\;
f_4(\mathbf{P})=\mathcal{W}(\mathbf{P};\mathcal{T}(\mathbf{P};\{p_i\}))
\Big] \\
\text{s.t.}\quad
& w_i/2 \le x_i \le W-w_i/2,\;\; h_i/2 \le y_i \le H-h_i/2,\\
& z_i \in \{1,\ldots,T\}, \quad \forall i\in\mathcal{V}.
\end{aligned}
\label{eq:MOO}
\end{equation}
where $f_1(\mathbf{P})$ denotes the total half-perimeter wirelength (HPWL) and is defined in Eq.~\eqref{eq:HPWL}, where $x_u=x_i$, $y_u=y_i$ for modules and $x_u=x_t$,  $y_u=y_t$ for terminals,
\begin{equation}
\small
    f_1(\mathbf{P})=\sum_{n\in nets}(\max_{u\in n} x_u-\min_{u\in n} x_u + \max_{u\in n} y_u - \min_{u\in n} y_u)
    \label{eq:HPWL}
\end{equation}
$f_2(\mathbf{P})$ represents the overlap and out-of-boundary penalties, which characterize placement legality. 
$\mathcal{T}(\mathbf{P};\{p_i\})$ and $\mathcal{W}(\mathbf{P};\mathcal{T}(\mathbf{P};\{p_i\}))$ represent the thermal map and warpage used to evaluate reliability, respectively.
The boundary and tier constraints ensure that each module remains within the chip outline and is assigned to a valid tier. 
We further consider a budget-constrained optimization setting, where at most $N$ candidate floorplans can be evaluated throughout the process.

\subsection{Overall Framework of the Proposed STELLAR-3D}

\begin{figure}[htp]
    \centering
    \includegraphics[width=\linewidth]{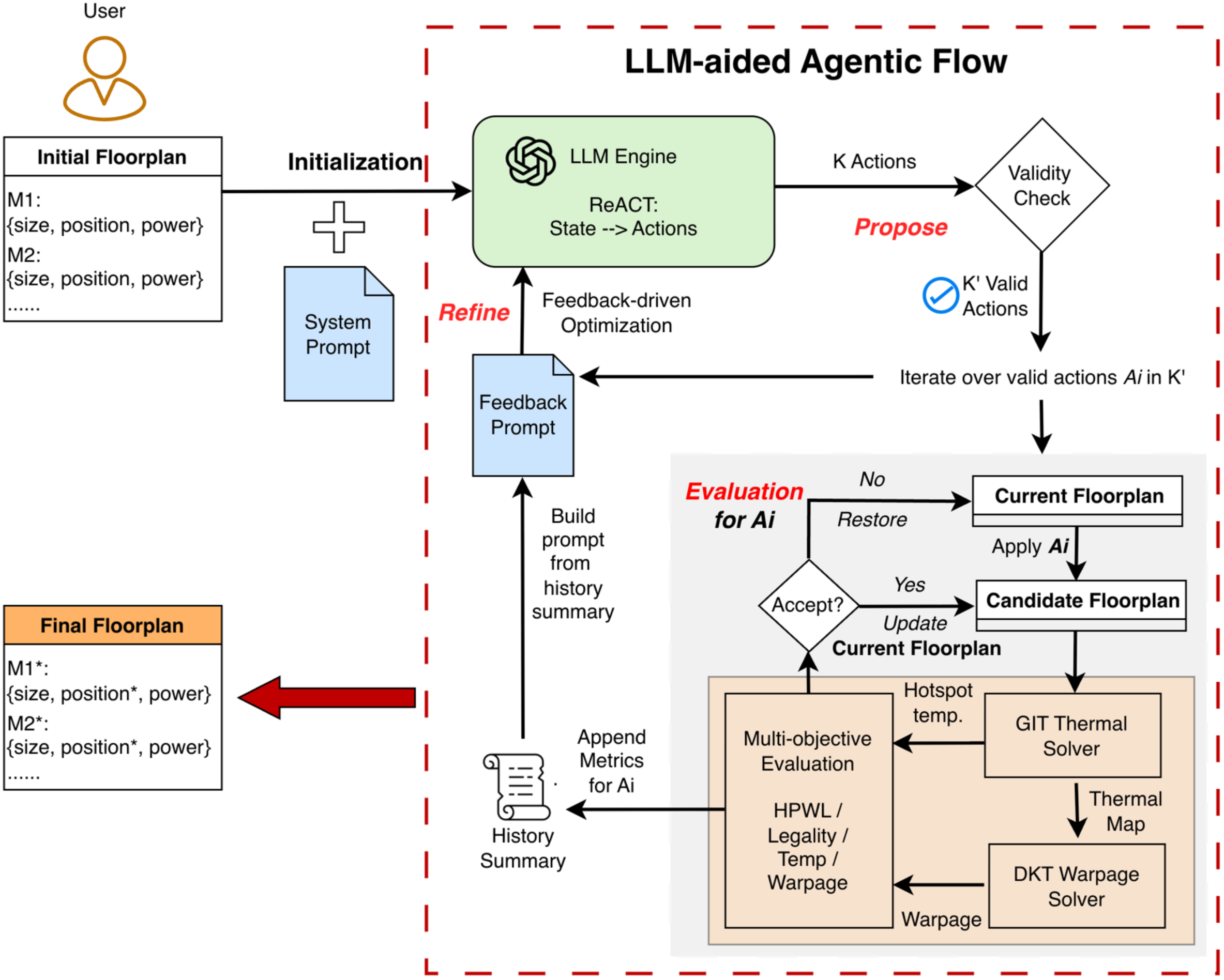}
    \caption{\small Overall framework of \textit{STELLAR-3D} for LLM-aided reliability-aware 3D IC floorplanning.}
    \label{fig:framework}
    \vspace{-5pt}
\end{figure}

The overall workflow of the proposed \textit{STELLAR-3D} is illustrated in Fig.~\ref{fig:framework}. 
Given a structured netlist-based representation of a 3D IC floorplan, including module attributes, net connectivity, die outline, and tier configuration, \textit{STELLAR-3D} performs iterative reliability-aware floorplan optimization through a closed-loop interaction between an LLM-based decision agent and external evaluators.

At each iteration, the current floorplan state is summarized into a structured prompt and passed to the LLM, which serves as a high-level optimization agent to generate $K$ candidate actions intended to progressively improve the current solution. Using multiple actions per query amortizes the LLM inference overhead and reduces the runtime compared with invoking the LLM for each individual modification. 
These actions are then evaluated sequentially within the current search loop. Under a fixed total action evaluation budget of $N$, the number of iterations is set to $\lfloor N/K \rfloor$.
Before evaluation, each LLM-generated action is subjected to a validity check to legalize minor geometric violations and discard malformed or semantically invalid actions.
Valid candidate actions are then applied to produce updated design configurations, which are evaluated by external evaluators in terms of HPWL, legality, hotspot temperature, and thermal warpage. 
Based on these evaluation results, infeasible or low-quality candidates are discarded by an SA-inspired acceptance policy, while promising solutions are retained for further refinement.

The evaluation outcomes are further converted into structured feedback and sent back to the LLM in the next iteration, forming a propose-evaluate-refine loop~\cite{ReACT, selfrefine, Beyond_ReACT}. 
Through this iterative process, the model gradually improves the candidate floorplan by balancing wirelength reduction, legality recovery, and reliability-aware optimization. 
The loop terminates when the evaluation budget is exhausted, and the best feasible floorplan found so far is returned as the final output.
\textit{STELLAR-3D} enables practical closed-loop optimization for reliability-aware 3D IC floorplanning by coupling an LLM-based decision agent with fast and accurate external evaluators. The prompt design, optimization strategy and evaluator construction are presented in the following subsections.

\subsection{Prompt Implementation}

\begin{figure}[htp]
    \centering
    \includegraphics[width=0.85\linewidth]{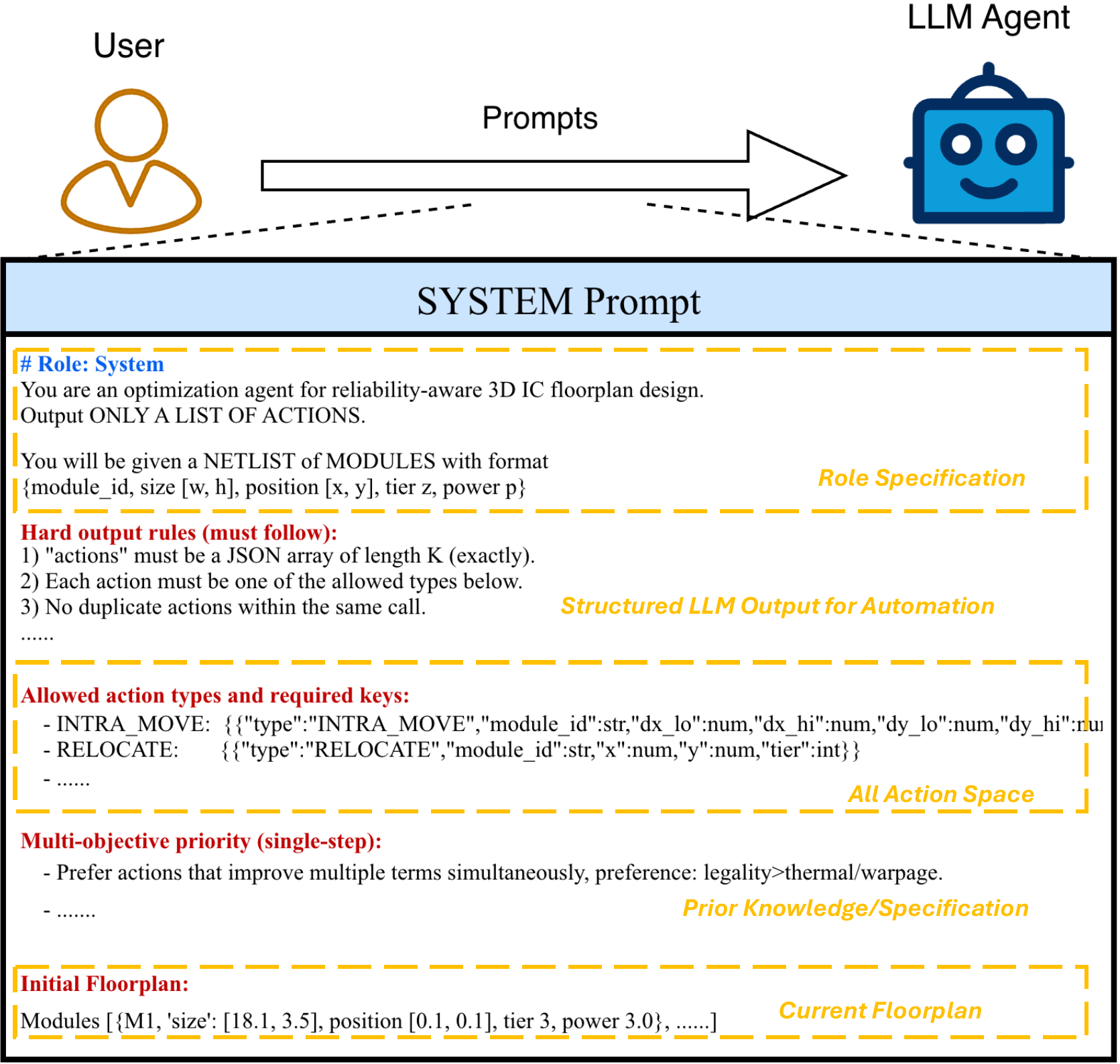}
    \vspace{-3pt}
    \caption{\small Structured system prompt for floorplan information and problem instructions.}
    \vspace{-10pt}
    \label{fig:system_prompt}
\end{figure}

\begin{figure}[htp]
    \centering
    \includegraphics[width=0.85\linewidth]{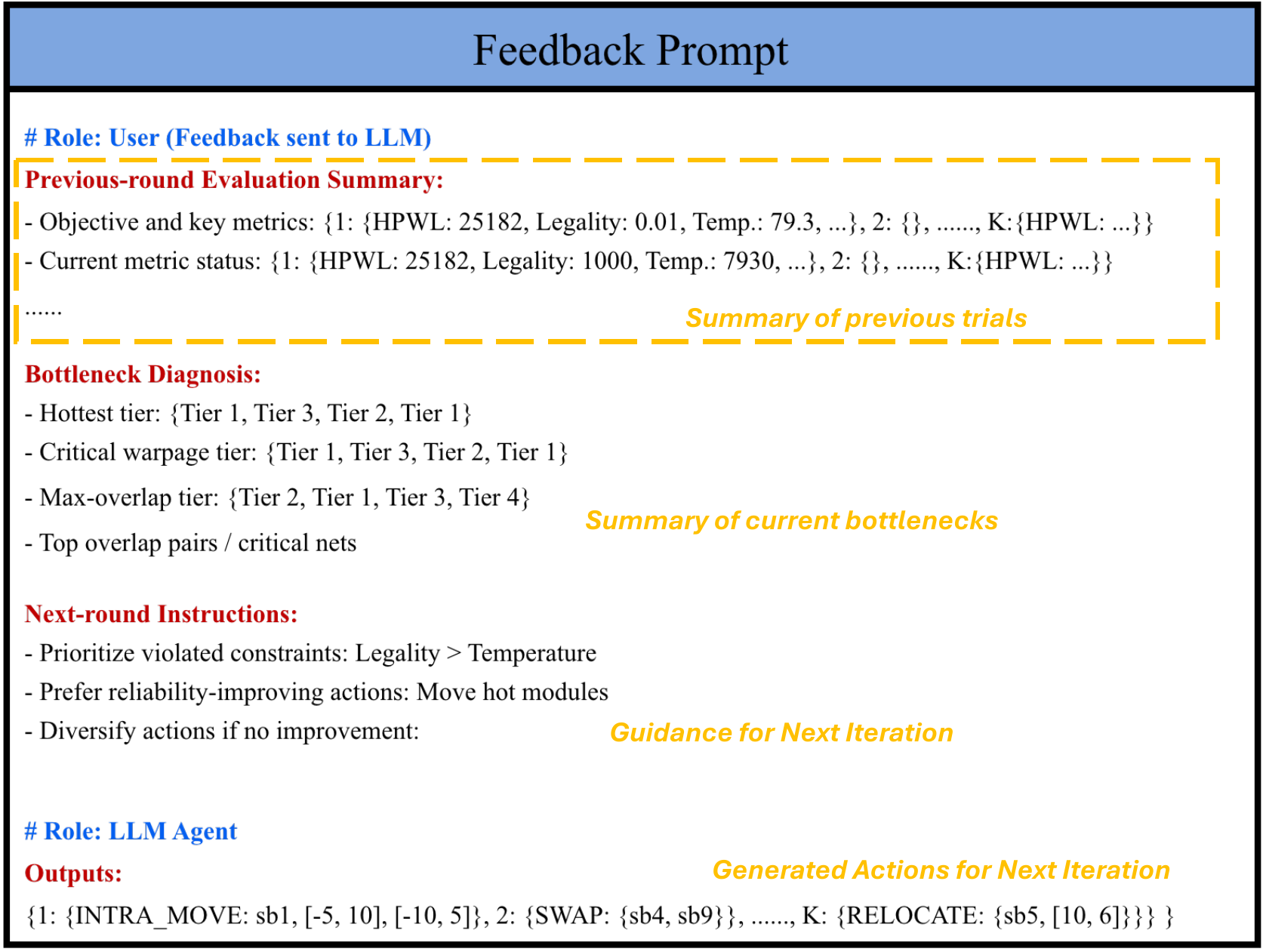}
    \vspace{-3pt}
    \caption{\small Structured iterative feedback prompt for action proposal.}
    \label{fig:feedback_prompt}
    \vspace{-5pt}
\end{figure}

Fig.~\ref{fig:system_prompt} and Fig.~\ref{fig:feedback_prompt} illustrate the two-stage prompt design used in our LLM-aided optimization framework, consisting of a fixed \emph{system prompt} and an iteration-dependent \emph{feedback prompt}. 
The system prompt provides persistent task definition and behavioral constraints, while the feedback prompt supplies round-by-round optimization context from the evaluators.

\paragraph{System prompt}
The system prompt remains fixed throughout the optimization process and defines the LLM as a reliability-aware 3D floorplanning agent. 
It specifies the optimization objective, design representation, allowable action space, and a structured output format to ensure that the generated actions are executable and easy to parse. 
In our implementation, allowable actions include 
1) INTRA\_MOVE that moves a module to specific distance within the current tier,
2) RELOCATE that assign a module a random position,
3) INTER\_MOVE that  moves a module to another tier,
4) SWAP that switch the position between two modules.
In addition, several lightweight domain heuristics are included to bias the model toward physically feasible decisions, such as prioritizing legality recovery under severe overlap and paying more attention to highly connected or power-dense modules when wirelength or thermal violations dominate.


\paragraph{Iterative feedback prompt}
The iterative feedback prompt is updated at each iteration to close the loop between the LLM and the external evaluators. 
At iteration $t$, it summarizes the current floorplan state and evaluation results, including metrics such as HPWL, legality penalty, thermal and warpage cost, together with concise diagnostics such as critical modules, congested regions, or dominant nets. 
When available, trend information from previous iterations is also included to indicate whether a candidate improves one objective at the expense of another. 
Based on this feedback, the LLM proposes the next action for floorplan refinement.

This two-level design separates persistent optimization semantics from dynamic search feedback, improving action validity, reducing prompt redundancy, and enabling a practical feedback-driven optimization loop.

\subsection{Acceptance Policy and Search Strategy}
To address the multi-objective problem, we employ a local search strategy to refine LLM-proposed modifications. 
The key issue is to maintain balance between exploration and exploitation, where exploration helps the search escape local minima induced by discrete moves and sharp penalty changes, while exploitation improves solution quality once major violations are reduced. 
To achieve this balance, we adopt an SA-inspired acceptance rule for candidate actions. 
This rule permits occasional uphill moves at high temperature and gradually enforces stricter acceptance as the temperature decreases, as described in Algo.~\ref{alg:rollout_sa}.

At each iteration t, the LLM proposes a $K$-size action sequence $\mathbf{a}_t=(a_{t,1},\ldots,a_{t,K})$. Unlike one-shot generation, we evaluate and gate each action sequentially. Specifically, action $a_{t,j}$ is applied to the current floorplan only if it passes a sanity check and is accepted by the SA criterion, otherwise the floorplan remains unchanged and we proceed to evaluate the next action in the sequence. This design turns the LLM into a proposal generator while keeping the optimization trajectory fully controlled by the evaluator and acceptance policy, improving stability and reducing the impact of occasional invalid or overly aggressive floorplan modifications.

Let $\ell=\mathcal{L}(\mathbf{P})$ denote the scalar loss of the current floorplan $\mathbf{P}$, and $\ell'=\mathcal{L}(\mathbf{P}')$ be the loss after applying a candidate action. We compute $\Delta=\ell'-\ell$, and accept the candidate action with probability as shown in Eq.~\eqref{eq:sa_accept},

\begin{equation}
\small
p_{\mathrm{acc}}(\Delta;\tau)=
\begin{cases}
1, & \Delta \le 0,\\
\exp(-\Delta/\tau), & \Delta>0,
\end{cases}
\label{eq:sa_accept}
\end{equation}
where $\tau$ is the temperature schedule. This acceptance rule enables occasional uphill moves to escape local minima induced by discrete swaps/tier changes and penalty cliffs from legality or reliability.

\begin{algorithm}[t]
\caption{\small LLM-guided iterative floorplan optimization with SA-inspired acceptance policy}
\label{alg:rollout_sa}
\begin{algorithmic}[1]
\small
\Require initial floorplan $\mathbf{P}_0$, objective function $\mathcal{L}(\mathbf{P})$, 
floorplan update $\mathcal{U}(\mathbf{P},a)$, validity checker $\textsc{Valid}(\mathbf{P},a)$, LLM engine for action generation $\texttt{LLM}(\cdot)$, evaluation budget $N$, 
number of LLM-proposed actions per iteration $K$, temperature schedule $\tau(\cdot)$
\Ensure Best floorplan $\mathbf{P}^{\star}$ and loss $\ell^{\star}$

\State $\mathbf{P} \gets \mathbf{P}_0$, \ $\ell \gets \mathcal{L}(\mathbf{P})$,\ $x_0\gets \emptyset$
\State $\mathbf{P}^{\star} \gets \mathbf{P}$, \ $\ell^{\star} \gets \ell$
\For{$t = 1$ to $\lfloor N/K\rfloor$}
    \State $x_t \gets \textsc{Summarize}(\mathbf{P}, \ell, \ell^{\star}, x_{t-1})$
    \State $\mathbf{a}_t=(a_{t,1},\ldots,a_{t,K}) \gets \texttt{LLM}(x_t)$
    \For{$j = 1$ to $K$}
        \If{$\textsc{Valid}(\mathbf{P}, a_{t,j})$}
            \State $\mathbf{P}' \gets \mathcal{U}(\mathbf{P}, a_{t,j})$, \ $\ell' \gets \mathcal{L}(\mathbf{P}')$, update summary $x_t$
            \State Accept $\mathbf{P}'$ with probability $\min\!\left(1,\exp\!\left(-\frac{\ell' - \ell}{\tau(t)}\right)\right)$
            \State If accepted, update $(\mathbf{P},\ell)\gets(\mathbf{P}',\ell')$
            \State If $\ell < \ell^{\star}$, update $(\mathbf{P}^{\star},\ell^{\star})\gets(\mathbf{P},\ell)$
        \EndIf
    \EndFor
\EndFor
\State \Return $\mathbf{P}^{\star}, \ell^{\star}$
\end{algorithmic}
\end{algorithm}


\begin{figure*}
    \centering
    \includegraphics[width=0.88\linewidth]{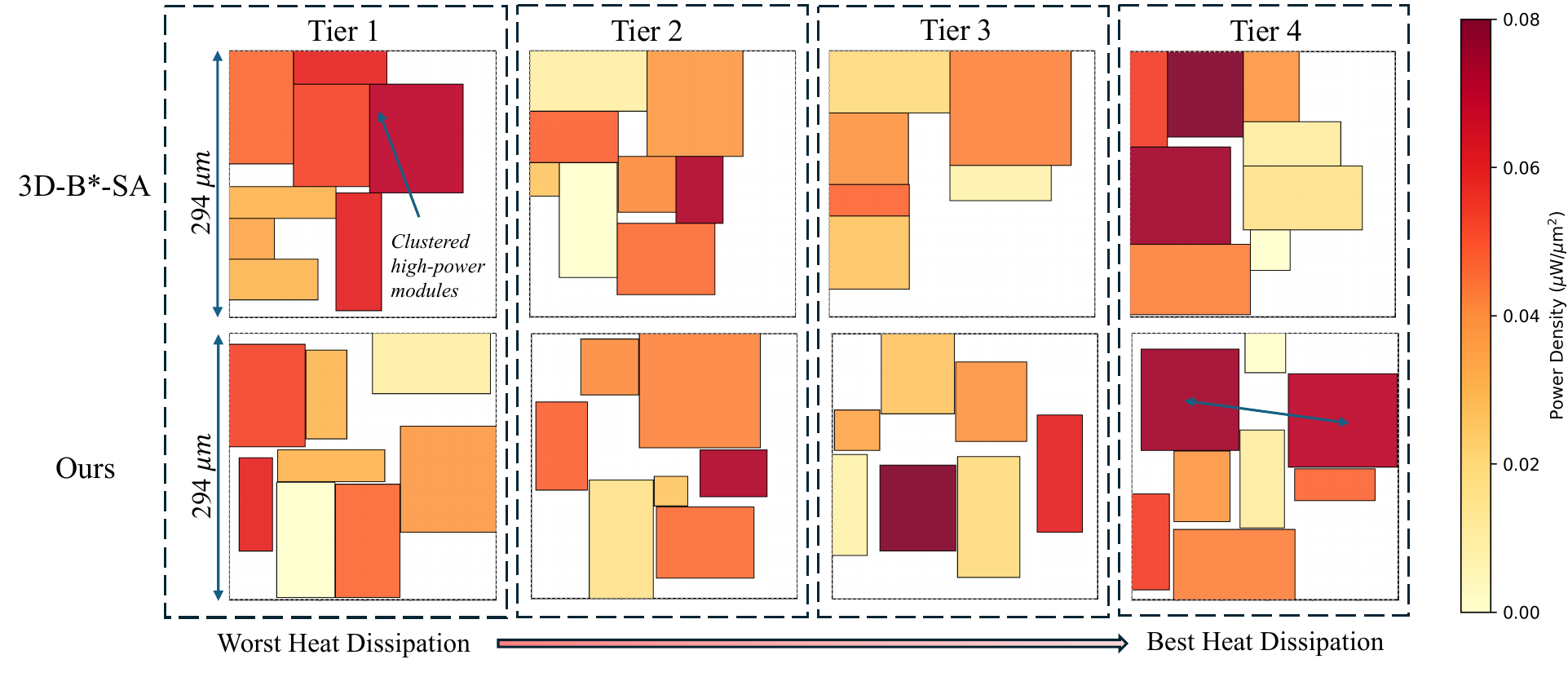}
    \vspace{-5pt}
    \caption{\small Comparison of four-tier floorplans generated by our proposed framework and 3D-B*-SA~\cite{B_tree_ASPDAC10} on the n30 benchmark.}
    \label{fig:floorplan}
    \vspace{-10pt}
\end{figure*}

\subsection{Temperature and Thermal Warpage Evaluation}

Machine Learning (ML) has been applied to various EDA learning tasks~\cite{LuZhang:ASPDAC'23, Lu:ICCAD'23, Lamichhane_ISQED26}. In particular, ML-based thermal and warpage predictors~\cite{Chen:ICCAD'23, Lu_ISLPED25, Lo_ICCAD25, Lu_Warpgnn_ISLPED26} can serve as fast surrogates for evaluating the thermal and mechanical feasibility of candidate floorplans. However, their effectiveness depends on sufficient task-specific training data and reliable generalization to unseen designs.
Therefore, in this work, we instead adopt efficient numerical estimators to assess temperature and thermal-warpage behavior within the framework. 
For each LLM-generated candidate, the estimator evaluates reliability-related temperature and warpage metrics, such as hotspot temperature and overall warpage. 
In particular, to preserve both efficiency and fidelity in warpage evaluation, we adopt a CLT~\cite{reddy2003mechanics}-based modeling framework and further revise the efficient formulation in~\cite{Lo_ICCAD24_EfficientWarpage}. 
For fast 3D thermal analysis, we build the thermal model based on~\cite{GIT_thermal}.
Both the solvers take floorplan information as input, and output the corresponding hotspot temperature and warpage metrics.

\section{Experimental Results}
\label{sec:ExperimentalResults}

\subsection{Experimental Setup}
\textbf{\textit{LLM Agentic Flow}}: 
The proposed \textit{STELLAR-3D} framework is implemented in Python/PyTorch. 
\textit{GPT-4.1} is employed as the backbone model of \textit{STELLAR-3D} due to its strong performance and cost--effectiveness~\cite{OpenAI_Pricing, OpenAI_Models}. 
The temperature is fixed at 0.7.
The LLM generates $K$=10 candidate actions per iteration, which provides a practical trade-off between search diversity and inference cost.
The evaluation budget is fixed at $N$=1000 across all studies for consistency.

\textbf{\textit{Metrics and Benchmarks}}: We use the following metrics to evaluate the overall performance of our proposed \textit{STELLAR-3D} and existing works:
1) \textit{HPWL}, 2) \textit{Legality}, 3) \textit{Temperature} and 4) \textit{Warpage}.
To fully evaluate the performance of our proposed \textit{STELLAR-3D} framework, we utilize 1) MCNC~\cite{MCNCbench} and GSRC~\cite{GSRCbench} benchmarks from realistic designs to demonstrate the real-world applicability of our proposed framework, and 2) Synthesized small-to-moderate-scale 3D floorplan designs adopted from~\cite{MCNCbench} that 
provide broader coverage of circuit sizes and topologies that are underrepresented in the original benchmarks.
To enable temperature and thermal warpage analysis, we randomly assign power densities in the range of 0–0.08~$\mu$W/$\mu$m$^2$ to modules, creating thermally stressed but plausible designs.
The number of tiers $T$ is selected as 4 and the floorplan outline is determined so that the general utilization of the area, defined as the total area of the module on the total area of placement of all tiers $T$, is 60\%.

\textit{\textbf{Baselines}}: 
For numerical comparison, we adopt 3D-B$^*$-SA~\cite{B_tree_ASPDAC10} as the baseline. For fairness, it uses the same allowable actions and the same thermal and warpage evaluators as \textit{STELLAR-3D}, and is further augmented with hotspot-temperature and thermal-warpage terms in the weighted objective.
The penalty factors are set to $\{\lambda_{\text{HPWL}}, \lambda_{\text{Leg}}, \lambda_{\text{T}}, \lambda_{\text{W}}\}$ =$\{1, 10^3, 2, 2\}$ and are kept the same in the acceptance policy of \textit{STELLAR-3D}.
The temperature- and warpage-related parameters in the evaluators are adopted from~\cite{GIT_thermal, Tsai_TCPMT20, Lo_ICCAD24_EfficientWarpage}. 
The thermal evaluation further considers top-side cooling for heat dissipation in the 3D stack, with tier 4 corresponding to the best cooling condition and tier 1 to the worst~\cite{samal2014fast, cao2019survey}.

\subsection{Ablation Study: Configurations of the FEM Solvers}
In our framework, a GIT-based thermal simulator and a DKT-based warpage estimator are used to provide reliability feedback, specifically hotspot temperature and thermal warpage, within the optimization loop.
Although these evaluators are substantially faster than full-order FEM solvers, high-resolution analysis remains costly when performed after each floorplan update.
By contrast, coarse resolutions may fail to capture local hotspots and thermo-mechanical gradients, yielding overly smoothed feedback that mislead the LLM agent during action selection.
Therefore, we examine the effect of evaluator resolution on closed-loop optimization behavior, and identify a practical operating point that balances computational cost and reliability-related performance.

\renewcommand{\arraystretch}{1.3} %
\begin{table}[htp]
\centering
\caption{\small Effects of FEM Resolution on Reliability Assessment}
\vspace{-3pt}
\resizebox{\columnwidth}{!}{
\begin{tabular}{c|c|cc|cc}
\hline\hline
\multirow{2}{*}{\begin{tabular}[c]{@{}c@{}}FEM \\ Resolution\end{tabular}} & \multirow{2}{*}{Circuit} & \multicolumn{2}{c|}{Average Runtime (s)} & \multicolumn{2}{c}{Metrics in Initial Floorplan} \\
                                                                           &                          & GIT~\cite{GIT_thermal}                & DKT~\cite{Lo_ICCAD24_EfficientWarpage}                 & Temperature ($^o$C)       & Warpage ($\mu m$)       \\ \hline\hline
\multirow{2}{*}{4}                                                         & n30                      & 0.015              & 0.004               & 67.58                 & 7.33         \\
                                                                           & ami49                     & 0.015	             &0.005              & 66.41                  & 1093.42          \\ \hline
\multirow{2}{*}{8}                                                         & n30                      & 0.030              & 0.014               & 87.96               & 6.76         \\
                                                                           & ami49                    & 0.034	  & 0.016		& 70.94    		& 896.62           \\ \hline
\multirow{2}{*}{16}                                                        & n30                      & 0.089	      & 0.078		&  95.02		&  6.30          \\
                                                                           & ami49                     & 0.091	     &   0.079		&    72.81		&  889.36         \\ \hline
\multirow{2}{*}{32}                                                        & n30                      & 0.333	  & 1.081		&  97.36		&  6.13         \\
                                                                           & ami49                     & 0.344	     & 1.128		&  73.44       & 836.45 \\ \hline
\multirow{2}{*}{64}                                                        & n30                      & 1.338	  & 65.240		&     97.36		& 6.16          \\
                                                                           & ami49                     & 1.328	     & 65.845		&   73.44		&  828.19          \\ \hline\hline
\end{tabular}
}
\label{tab:FEM_ablation}
\vspace{-5pt}
\end{table}

Tab.~\ref{tab:FEM_ablation} reports the results of thermal and warpage analysis under different FEM resolutions for two circuits.
As the FEM resolution increases from 4 to 64, both circuits exhibit higher estimated hotspot temperatures and slightly lower warpage values, while the runtime rises sharply, especially for the DKT solver. 
Meanwhile, both thermal and warpage estimates change only marginally beyond resolution 32. 
These results show that coarse resolutions distort reliability evaluation, while very high resolutions yield only marginal accuracy gains at much higher cost.
Consequently, a moderate resolution of 16 is adopted as a practical operating point for \textit{STELLAR-3D} and is used in the following studies.

\subsection{Overall Performance of \textit{STELLAR-3D}}
\label{sec:main_result}

\renewcommand{\arraystretch}{1.3} %
\begin{table*}[!htp]
\centering
\caption{\small Comparison between our proposed STELLAR-3D and 3D-B$^*$-SA method~\cite{B_tree_ASPDAC10}}
\vspace{-3pt}
\resizebox{\textwidth}{!}{
\begin{tabular}{cc||cc|cc|cc|cc}
\hline\hline
\multicolumn{2}{c||}{\multirow{2}{*}{Circuits}}           & \multicolumn{2}{c|}{HPWL ($\mu m$)} & \multicolumn{2}{c|}{Legality} & \multicolumn{2}{c|}{Temperature ($^o$C)} & \multicolumn{2}{c}{Warpage~($\mu$m)} \\
\multicolumn{2}{c||}{}                                    & 3D-B*-SA   & Ours       & 3D-B*-SA      & Ours       & 3D-B*-SA        & Ours         & 3D-B*-SA     & Ours       \\ \hline\hline
\multicolumn{1}{c|}{\multirow{5}{*}{\begin{tabular}[c]{@{}c@{}}Realistic\\ \cite{MCNCbench, GSRCbench}\end{tabular}}}  & ami33 & 42238.20$\pm$4087.78    & 44203.64$\pm$1179.96   & 0.000$\pm$0.000           & 0.002$\pm$0.001      & 76.96$\pm$3.13             & 73.40$\pm$5.02      & 35.21$\pm$1.67         & 34.01$\pm$1.09     \\
\multicolumn{1}{c|}{}                            & ami49 & 769594.85$\pm$40198.87    & 933967.59$\pm$46108.67  & 0.006$\pm$0.012           & 0.007$\pm$0.006      & 79.01$\pm$2.54             & 77.31$\pm$3.46       & 543.97$\pm$25.67         & {533.28}$\pm$12.66     \\
\multicolumn{1}{c|}{}                            & n10   & 22701.46$\pm$1591.90      & 22570.77$\pm$2516.25   & 0.000$\pm$0.000          & 0.000$\pm$0.000      & 76.19$\pm$4.06             & 71.64$\pm$2.29       & 3.51$\pm$0.16           & {3.43}$\pm$0.04      \\
\multicolumn{1}{c|}{}                            & n30   & 67047.46$\pm$987.13     & 73675.88$\pm$1459.45   & 0.000$\pm$0.000           & 0.000$\pm$0.000      & 74.59$\pm$4.13             & 70.36$\pm$1.45       & 3.19$\pm$0.12           & 3.19$\pm$0.10       \\
\multicolumn{1}{c|}{}                            & n50   & 86702.11$\pm$2280.50     & 104306.35$\pm$373.11  & 0.000$\pm$0.000           & 0.001$\pm$0.000      & 77.19$\pm$2.65             & 74.32$\pm$3.46       & 3.05$\pm$0.07           & {2.94}$\pm$0.08       \\ \hline\hline
\multicolumn{1}{c|}{\multirow{4}{*}{Synthesized}} & syn15 & 41060.65$\pm$1010.55             &    43777.34$\pm$525.67        &   0.000$\pm$0.000              &     0.000$\pm$0.000       &  73.62$\pm$4.24                 &    71.59$\pm$2.32          &   3.72$\pm$0.10             &     3.64$\pm$0.14       \\
\multicolumn{1}{c|}{}                            & syn20 &   51849.59$\pm$1338.35           &   55147.36$\pm$966.49        &      0.003$\pm$0.005            &   0.000$\pm$0.000         &     73.81$\pm$3.14              &    71.05$\pm$3.31          &       3.14$\pm$0.17         &  2.85$\pm$0.07          \\
\multicolumn{1}{c|}{}                            & syn25 &    66873.48$\pm$937.27          &   74698.21$\pm$1427.21         &   0.000$\pm$0.000              &     0.000$\pm$0.000       &    73.97$\pm$2.00               &    72.74$\pm$2.22          &   2.88$\pm$0.09             &     2.71$\pm$0.02       \\ \hline
\multicolumn{2}{c||}{\textbf{Average (\textit{Norm.})}} & \textbf{1$\times$}        &      \textbf{1.09$\times$} & \textbf{0.001} & \textbf{0.001 }   &    \textbf{1$\times$}     &    \textbf{0.962$\times$}        & \textbf{1$\times$}     &  \textbf{0.964$\times$}  \\
\hline\hline
\end{tabular}
}
\label{tab:main}
\vspace{-8pt}
\end{table*}

We evaluate \textit{STELLAR-3D} against an SA-based 3D-B$^*$-SA method~\cite{B_tree_ASPDAC10} as the baseline.
Tab.~\ref{tab:main} reports the numerical comparison on various benchmarks in terms of HPWL, legality, hotspot temperature, and thermal warpage.
Each circuit is evaluated on 10 random seeds to eliminate the impact of randomness.
Overall, \textit{STELLAR-3D} consistently improves the reliability-related metrics, particularly temperature and warpage, across the evaluated benchmarks.
On average, \textit{STELLAR-3D} reduces hotspot temperature and thermal warpage by 3.8\% and 3.6\%, respectively.
These results suggest that the proposed closed-loop LLM framework can generate floorplan solutions that are more favorable from a reliability perspective than the 3D-B$^*$-SA baseline.
Fig.~\ref{fig:floorplan} shows an example of the final 4-tier floorplans for the n30 benchmark generated by \textit{STELLAR-3D} and 3D-B$^*$-SA.
The comparison shows that \textit{STELLAR-3D} tends to place more high-power modules on upper tiers with better heat dissipation and to separate hot modules while maintaining a relatively compact floorplan, thereby producing a more reliability-aware solution.

At the same time, the results also reveal a non-trivial trade-off between interconnect quality and reliability, with an average 9\% increase in wirelength across all tested circuits.
While \textit{STELLAR-3D} achieves clear improvements in temperature and warpage, HPWL degradation becomes more noticeable on larger benchmarks such as ami49 and n50.
This suggests that the current framework tends to favor a reliability-oriented solution, but still faces difficulty in maintaining an ideal HPWL--reliability trade-off as circuit size increases.

\subsection{Runtime Breakdown and Cost Analysis of \textit{STELLAR-3D}}

To assess the efficiency of the proposed framework, we report the average runtime breakdown on three representative benchmarks in Tab.~\ref{tab:runtime}.
The results show that LLM response generation dominates the end-to-end runtime, accounting for about 90\% of the total runtime across all tested circuits.
This suggests that the main bottleneck lies in online LLM inference rather than in the numerical reliability analysis modules, and that local deployment could further improve efficiency.

\renewcommand{\arraystretch}{1.3} %
\begin{table}[htp]
\centering
\caption{\small Breakdown of average runtime of \textit{STELLAR-3D} in one iteration.}
\resizebox{\linewidth}{!}{
\begin{tabular}{c|ccccc}
\hline\hline
\multirow{2}{*}{Circuit} & \multicolumn{5}{c}{\textit{STELLAR-3D} Framework}                                                                                                                                                                                                                                                                    \\ \cline{2-6} 
                         & \begin{tabular}[c]{@{}c@{}}LLM Response \\ Generation (s)\end{tabular} & \begin{tabular}[c]{@{}c@{}}Thermal \\ Analysis (s)\end{tabular} & \begin{tabular}[c]{@{}c@{}}Warpage \\ Analysis (s)\end{tabular} & \multicolumn{1}{c|}{Others (s)} & \begin{tabular}[c]{@{}c@{}}Total \\ Runtime (s)\end{tabular} \\ \hline\hline
n10                      & 7.989                                                                  & 0.526                                                           & 0.231                                                           & \multicolumn{1}{c|}{0.035}      & 8.780                                                        \\
n30                      & 7.646                                                                  & 0.515                                                           & 0.233                                                           & \multicolumn{1}{c|}{0.040}      & 8.434                                                        \\
n50                      & 7.855                                                                  & 0.523                                                           & 0.241                                                           & \multicolumn{1}{c|}{0.044}      & 8.664                                                        \\ \hline\hline
\end{tabular}
}
\label{tab:runtime}
\end{table}

We also analyze the token consumption of \textit{STELLAR-3D} to estimate the inference cost of the proposed optimization framework.
Since each iteration requires the LLM to process the current design-state summary together with evaluator feedback, the input token count naturally grows with circuit size.
The input token count per iteration increases from about 4,070 tokens for n10 to around 7,000–7,500 tokens for larger benchmarks such as ami49 and n50.
In contrast, the output token count remains relatively stable at about 290–370 tokens per iteration because the LLM produces a structured action sequence.
These observations indicate that the inference cost of \textit{STELLAR-3D} is dominated primarily by the input context.
Since the output token count remains small and well controlled, the overall inference cost stays practical for reliability-aware floorplan optimization.

\subsection{Discussions on Scalability}
\label{sec:scalability}

As shown in Sec.~\ref{sec:main_result}, \textit{STELLAR-3D} is effective on small-to-moderate-scale circuits, where it achieves clear improvements in reliability metrics. 
However, solution quality degrades as circuit size increases because maintaining a favorable HPWL–reliability trade-off becomes increasingly challenging.

\begin{figure}[htp]
    \centering
    \includegraphics[width=0.95\linewidth]{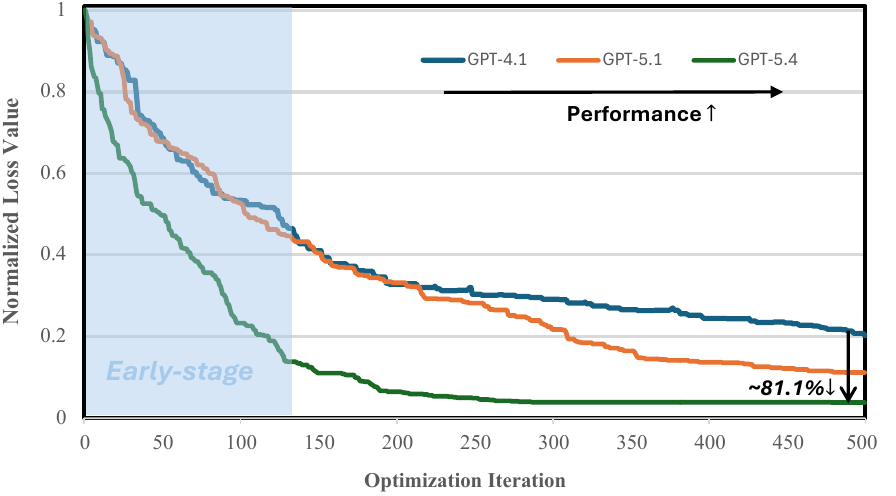}
    \vspace{-5pt}
    \caption{\small Optimization trajectories of \textit{STELLAR-3D} with different LLM backbones on the MCNC n100 benchmark.}
    \label{fig:scalability}
    \vspace{-10pt}
\end{figure}

Fig.~\ref{fig:scalability} shows the optimization trajectories of \textit{STELLAR-3D} with different LLM backbones on the MCNC n100 benchmark. The reasoning effort for both GPT-5.1 and GPT-5.4 is set to \textit{low}. Starting from the same initial floorplan, stronger backbones consistently achieve lower weighted loss values throughout the search process. In particular, GPT-5.4 converges to a substantially better solution than GPT-5.1 and GPT-4.1 under the same budget of 500 inferences, reducing the final normalized loss by 81.1\% relative to GPT-4.1. This result highlights the importance of backbone capability and suggests that the performance degradation on larger circuits is not caused solely by limitations of the framework itself.

Nevertheless, stronger backbones alone do not fully address the issue. As circuit size grows, the action space expands, prompt summarization becomes more difficult, and local edits become less effective under the coupled constraints of HPWL, legality, temperature, and thermo-mechanical reliability. Therefore, although \textit{STELLAR-3D} is currently most effective on small-to-moderate-scale benchmarks, improving scalability to larger circuits remains an important direction for future work.
\section{Conclusion}
\label{sec:Conclusion}
In this paper, we introduced \textit{STELLAR-3D}, an LLM-aided framework for reliability-aware 3D IC floorplanning. 
In the proposed framework, the LLM serves as an adaptive decision-making agent that iteratively proposes floorplan actions, while fast numerical thermal and warpage evaluators provide quantitative feedback for floorplan refinement. 
Through this closed-loop optimization process, \textit{STELLAR-3D} enables reliability-aware design exploration under multi-physics considerations. 
Numerical experiments on multiple 3D IC benchmarks show that \textit{STELLAR-3D} reduces hotspot temperature and thermal warpage by 3.8\% and 3.6\%, respectively, on small-to-moderate-scale circuits, while maintaining competitive wirelength performance with an average HPWL overhead of 9\%. 
These results suggest that LLM-aided closed-loop optimization is a promising direction for reliability-aware 3D IC physical design.

\bibliographystyle{ieeetr}
\bibliography{ref/EM_basics, ref/mscad, ref/neural_network, ref/LLM, ref/Floorplan, ref/warpage}

\end{document}